\RequirePackage{fix-cm}
\documentclass[USenglish,onecolumn]{article}
\usepackage[utf8]{inputenc}
\usepackage[big]{dgruyter-arxiv}
\makeatletter
\RequirePackage{algorithm,algpseudocode}
\def\plist@algorithm{Algorithm\space}
\providecommand*{\toclevel@schapter}{0}
\providecommand*{\toclevel@algorithm}{0}
\RequirePackage{enumitem,needspace,placeins,microtype}
\graphicspath{{figures/}}
\renewcommand{\Affilfont}{\sffamily\small\raggedright}
\newcommand{\JMCemail}[1]{\href{mailto:#1}{\nolinkurl{#1}}}

\theoremstyle{dgthm}
\newtheorem{theorem}{Theorem}[section]
\newtheorem{proposition}[theorem]{Proposition}
\newtheorem{lemma}[theorem]{Lemma}
\newtheorem{corollary}[theorem]{Corollary}
\theoremstyle{dgdef}
\newtheorem{definition}[theorem]{Definition}
\newtheorem{remark}[theorem]{Remark}

\ifdefined\pdfgentounicode
  \input{glyphtounicode}
\fi
\renewcommand{\arraystretch}{1.12}
\setlist{topsep=0.5\baselineskip,itemsep=2pt,parsep=0pt}
\newenvironment{dataavailability}
  {\Env@EndOfContrib{Data availability}}
  {\endEnv@EndOfContrib}

\def\ps@jmcfirst{%
  \ps@plain
  \def\@oddfoot{\hfil{\sffamily\small\thepage}\hfil}%
  \let\@evenfoot\@oddfoot}
\makeatother

\hypersetup{
  pdftitle={Predicate-aware coset geometry for restricted lattice search},
  pdfauthor={Fengxia Liu, Zixian Gong, Zhiming Zheng, Maozhi Xu},
  pdfsubject={Integer predicates, coset geometry, and certified lattice enumeration},
  pdfkeywords={restricted SVP, lattice enumeration, integer linear predicates, coset geometry, closest vector problem},
  hypertexnames=false,
  hidelinks
}

\begin{document}
\articletype{Preprint}
\author[1]{Fengxia Liu}
\author*[2]{Zixian Gong}
\author[3]{Zhiming Zheng}
\author[4]{Maozhi Xu}
\affil[2]{Renmin University of China, Beijing 100872, P.~R.~China;
  \mbox{E-mail: \JMCemail{artoriasgong@ruc.edu.cn}}}
\affil[1]{Great Bay University, Dongguan, Guangdong 523808, P.~R.~China;
  \mbox{E-mail: \JMCemail{shunliliu@gbu.edu.cn}}}
\affil[3]{Beihang University, Beijing 100191, P.~R.~China;
  \mbox{E-mail: \JMCemail{zzheng@pku.edu.cn}}}
\affil[4]{Great Bay University, Dongguan, Guangdong 523808, P.~R.~China;
  \mbox{E-mail: \JMCemail{xumz@gbu.edu.cn}}}
\title{Predicate-aware coset geometry for restricted lattice search}
\runningauthor{F. Liu et al.}
\runningtitle{Predicate-aware restricted lattice search}
\abstract{We study exact lattice search under primitive integer linear predicates.
A dual representer bounds the layer indices inside a ball.
Integer completion then reduces bounded search to lower-rank shortest
and closest vector problems.
At each enumeration node, we derive the exact continuous predicate range
from Gram--Schmidt data and combine it with a prefix congruence.
Testing both conditions on the same value preserves complete listing
and minimum search.
Compatible completions preserve the certificate.
With a completion column fixed, optimizing a compatible normal is an
affine closest vector problem in the dual lattice.
Exact-arithmetic checks validate the implementation.
Paired synthetic experiments distinguish node savings from preparation
and traversal costs.}
\startpage{1}
\maketitle
\thispagestyle{jmcfirst}

\section{Introduction}
\label{sec:intro}

\subsection{Motivation and approach}
\label{sec:motivation}
Lattice attacks often require a short vector with an additional
algebraic property. The shortest vector problem (SVP) addresses the norm
requirement, but its output need not satisfy the other condition.
Restricted SVP includes this predicate in the search
problem~\cite{wangxiaogu2025rsvp}.

Kannan embedding gives a basic example. An embedded vector with
coefficient zero in the embedding direction belongs to the original
lattice and contains no target term. Coefficients $1$ and $-1$ encode
target approximation up to sign~\cite{kannan1987minkowski,miccianciogoldwasser2002,
wangxiaogu2025rsvp}. A useful output must therefore have the prescribed
coefficient. A unimodular basis change represents this coefficient as
an integer linear form, which may involve several enumeration
coordinates.

For a lattice basis $B$, we focus on constraints $p^{\top}z\in C$,
where $z$ is an integer coefficient vector, $p$ is primitive, and
$C\subseteq\mathbb Z$. We seek a shortest nonzero lattice vector
satisfying the constraint. Inside a prescribed ball, we consider minimum
search, complete listing, and certification of absence.

\label{sec:intro-problem}

The predicate acts on integer coefficients, while the norm acts on their
lattice image. A dual representer connects these constraints and bounds
the possible layer indices. Conditioning the same form on a fixed suffix
gives its exact continuous range through Gram--Schmidt orthogonalization
(GSO). The search combines this range with integer congruence before
completing the remaining coefficients.

A change of integer coordinates transports the prescribed linear form.
A compatible completion represents that fixed form and preserves its
certified geometry. Selecting a new normal is a separate optimization
problem when the application permits it.

\subsection{Contributions}
\label{sec:intro-contributions}

Our main contributions are as follows.

\begin{enumerate}[leftmargin=*,itemsep=3pt]

\item \emph{Certified layer and quotient geometry.}
We connect the finite-radius certificate for $p^{\top}z\in C$
to the conditional enumeration test
(Proposition~\ref{thm:trinity}).
Theorem~\ref{thm:exact-layers} reduces exact layer search to standard
lower-rank SVP and CVP.
Jointly primitive restrictions give a coupled quotient ellipsoid and its kernel
and GSO identities
(Theorems~\ref{thm:rank-k-representer-identity} and
\ref{thm:rank-k-completion-geometry-trinity}).

\item \emph{Completion invariance and normal design.}
Compatible completions preserve the certified geometry of a fixed
predicate (Corollary~\ref{thm:obstruction}).
Equivalent nonempty finite layer unions have primitive normals equal
up to sign (Proposition~\ref{prop:finite-predicate-rigidity}).
With a completion column fixed, compatible-normal optimization is an
affine dual-lattice CVP
(Theorem~\ref{thm:affine-cvp}).
Corollary~\ref{thm:transfer} transfers approximation quality to
certified width while retaining finite-radius floor terms.

\item \emph{Certified predicate-aware enumeration.}
Theorem~\ref{thm:gso-predicate-recurrence} gives the exact continuous
predicate range at each GSO state.
A prefix gcd supplies an integer refinement
(Corollary~\ref{cor:gso-congruence}).
Under the stated arithmetic conventions, the tests preserve complete
listing and minimum search (Proposition~\ref{prop:single-tree-pruning}).
Proposition~\ref{prop:layer-subtree-equivalence} identifies matched
layer and kernel-CVP trees.

\item \emph{Reference implementation and mechanism validation.}
Independent checks test complete outputs and return semantics.
Matched sweeps separate interval savings, congruence savings, and overhead.
A dense-embedding benchmark compares the complete preparation and search
costs of leaf-filtered, predicate-aware, and layered listing.

\end{enumerate}

\subsection{Related work}
\label{sec:intro-related}

Albrecht and Heninger~\cite{albrechtheninger2021predicate} formulate
bounded distance decoding (BDD) and unique SVP (uSVP) with a predicate.
This retains application information that a norm-only formulation may lose.
Work on nonce-leakage attacks develops their evaluation and
combination~\cite{xu2023predicate,gao2025nonce}.
General restricted-SVP methods control candidate generation for such
tests~\cite{wangxiaogu2025rsvp}.

Linear side information also has geometric consequences.
Dachman-Soled et al.~\cite{dachmansoled2020sideinfo} derive exact-hint
slices and the primitive-dual slice-volume identity used here.
Primitive completion and integer kernels are standard
tools~\cite{cohen1993,storjohann2000}.
Lower-rank SVP and affine-layer closest vector problems (CVP) supply the
corresponding solving
subproblems~\cite{kannan1987minkowski,babai1986,agrell2002closest}.

Classical enumeration provides recursive norm
constraints~\cite{finckepohst1985,schnorreuchner1994}.
Xu and Hassibi~\cite{xuhassibi2007constraints} already use linear
necessary optimality conditions for exact closest-point search.
Extreme and discrete pruning analyze chosen search regions or
partition cells~\cite{gama2010lattice,aono2017random,luan2023discrete}.
A global layer bound concerns complete vectors. Enumeration fixes only
a suffix of coefficients. To use the linear constraint during this search,
we need necessary tests for the unfinished assignment.

Reduction, final search, and implementation overhead require separate
cost models~\cite{chennguyen2011bkz,xia2024twostep,ducas2022overheads}.
Volume-based estimates can fail when admitted lattice points concentrate
in a lower-dimensional subspace~\cite{aononguyen2025tiny}.
We therefore distinguish geometric certificates, node visits, and
elapsed time.

\begin{table}[!htbp]
\centering
\setlength{\tabcolsep}{4pt}
\renewcommand{\arraystretch}{1.08}
\caption{Relation to representative prior results.}
\label{tab:related-methods}
\begin{tabularx}{\linewidth}{@{}>{\raggedright\arraybackslash}p{.21\linewidth}>{\raggedright\arraybackslash}p{.32\linewidth}>{\raggedright\arraybackslash}X@{}}
\toprule
Feature & Representative prior work & This work \\
\midrule
Layer certificates
& Exact hints define lattice slices and their
covolumes~\cite{dachmansoled2020sideinfo}.
& Connect finite layer bounds to conditional enumeration tests
(Sections~\ref{sec:rankone} and~\ref{sec:algs}). \\
\addlinespace
Integer filtering
& Leaf predicates~\cite{albrechtheninger2021predicate} and
linear inequalities~\cite{xuhassibi2007constraints} support search.
& Test the same value against a conditional interval and prefix
congruence (Corollary~\ref{cor:gso-congruence}). \\
\addlinespace
Search guarantees
& Leaf-predicate enumeration supports minimum search and complete
listing~\cite{albrechtheninger2021predicate}.
Discrete pruning lists selected cells~\cite{aono2017random}.
& Prove that the added tests preserve exhaustive-search guarantees
(Proposition~\ref{prop:single-tree-pruning}). \\
\addlinespace
Reduced coordinates
& Embedding constructions encode target predicates in chosen
coordinates~\cite{albrechtheninger2021predicate}.
& Transport $p'=S^{\top}p$ under $B'=BS$ to preserve the task and
certificate (Remark~\ref{prop:coordinate-covariance}). \\
\addlinespace
Normal design
& Candidate-generation parameters control norm and search
cost~\cite{wangxiaogu2025rsvp}.
& Separate completion invariance from fixed-column dual normal
optimization (Section~\ref{sec:design}). \\
\bottomrule
\end{tabularx}
\end{table}

\FloatBarrier

\subsection{Organization}
\label{sec:intro-organization}

Section~\ref{sec:prelim} fixes notation and computational conventions.
Section~\ref{sec:rankone} develops the certified layer geometry.
Section~\ref{sec:design} distinguishes completion choices from normal design. Section~\ref{sec:algs} gives the enumeration rule, and
Section~\ref{sec:experiments} reports the exact checks.
Section~\ref{sec:conclusion} concludes. The appendices contain proofs and
auxiliary results.

\section{Preliminaries}
\label{sec:prelim}
We use column bases. Coefficient vectors lie in $\mathbb R^n$;
their images lie in $\operatorname{span}(B)\subseteq\mathbb R^m$.

\subsection{Lattices, search and Gram--Schmidt data}
\label{sec:prelim-lattices}

Let $B=[b_1\ \cdots\ b_n]\in\mathbb R^{m\times n}$ have full column
rank. Write $\Lambda(B)=B\mathbb Z^n$, $G=B^{\top}B\succ0$ and
$\Delta_B=\sqrt{\det G}$. The last quantity is the $n$-dimensional
covolume in $\operatorname{span}(B)$, including when $m>n$.
Unless stated otherwise, norms and inner products are Euclidean. Two
bases of the same lattice differ by right multiplication by a matrix in
$\mathrm{GL}_n(\mathbb Z)$
\cite{miccianciogoldwasser2002,cassels1997}.

SVP minimizes $\|Bz\|_2$ over $z\in\mathbb Z^n\setminus\{0\}$,
with optimum $\lambda_1(\Lambda(B))$.
CVP minimizes $\|Bz-t\|_2$ over $z\in\mathbb Z^n$ for a target
$t\in\mathbb R^m$. A $\gamma$-CVP oracle, for $\gamma\ge1$, returns a lattice vector at
distance at most $\gamma\operatorname{dist}(t,\Lambda(B))$ from $t$.

\paragraph{Orthogonalization and enumeration.}
\label{sec:prelim-gso}
The Gram--Schmidt vectors and coefficients are
\[
b_i^*=b_i-\sum_{j<i}\mu_{i,j}b_j^*,\qquad
\mu_{i,j}=\frac{\langle b_i,b_j^*\rangle}{\|b_j^*\|_2^2}
\quad(j<i),\qquad r_i=\|b_i^*\|_2.
\]
With the usual empty-sum convention, $b_1^*=b_1$. These vectors
need not belong to the lattice, but $\Delta_B=\prod_i r_i$ and
\begin{equation}
\label{eq:gso-norm}
\|Bz\|_2^2=\sum_{i=1}^n r_i^2
 \left(z_i+\sum_{j>i}\mu_{j,i}z_j\right)^2.
\end{equation}
Schnorr--Euchner enumeration fixes coefficients from $z_n$ toward $z_1$
\cite{schnorreuchner1994}. If the fixed suffix contributes $D_{i+1}\le R^2$,
the next interval has center $-\sum_{j>i}\mu_{j,i}z_j$ and half-length
$\sqrt{R^2-D_{i+1}}/r_i$.

A Lenstra--Lenstra--Lov\'asz (LLL) reduced basis is size-reduced, $|\mu_{i,j}|\le1/2$, and satisfies
$\delta r_i^2\le\|b_{i+1}^*+\mu_{i+1,i}b_i^*\|_2^2$ for
$\delta\in(1/4,1)$~\cite{lll1982}. The geometric identities below
require no basis reduction.

\subsection{Primitive vectors and integer completion}
\label{sec:prelim-completion}
A vector $p\in\mathbb Z^n$ is primitive if
$\gcd(p_1,\ldots,p_n)=1$. Such a vector extends to a unimodular row or column.
The map $p^{\top}:\mathbb Z^n\to\mathbb Z$ is then surjective, so
some integer $q$ satisfies $p^{\top}q=1$.
B\'ezout reduction or integer normal forms provide exact
constructions~\cite{cohen1993,storjohann2000}. Throughout, a kernel
basis means a basis of the full integer kernel, not of a finite-index
sublattice.
\begin{definition}[Unimodular completion]
\label{def:completion}
A completion is $T=[W~q]\in\mathrm{GL}_n(\mathbb Z)$, with
$W\in\mathbb Z^{n\times(n-1)}$, $q\in\mathbb Z^n$ and associated
primitive normal $p^{\top}=e_n^{\top}T^{-1}$. Thus
\begin{equation}
\label{eq:prelim-pq}
p^{\top}W=0,\qquad p^{\top}q=1.
\end{equation}
\end{definition}
Its integer kernel is $K_p=W\mathbb Z^{n-1}=\ker(p^{\top})\cap\mathbb Z^n$,
a saturated rank-$(n-1)$ lattice. Since $T^{-1}$ is integral, every
integer coefficient vector has the unique decomposition
\begin{equation}
\label{eq:prelim-decomp}
z=Wy+cq,\qquad y\in\mathbb Z^{n-1},\qquad c=p^{\top}z\in\mathbb Z,
\end{equation}
and consequently
\begin{equation}
\label{eq:prelim-layer}
Bz=BWy+cBq.
\end{equation}
The affine layer indexed by $c$ is
\[
\Lambda_c(B,p)
=
\Lambda(BW)+cBq.
\]
The layer depends only on $(B,p,c)$. Replacing $W$ by $WV$ for
$V\in\mathrm{GL}_{n-1}(\mathbb Z)$, or $q$ by $q+Wu$ for
$u\in\mathbb Z^{n-1}$, preserves $\Lambda_c(B,p)$.
Section~\ref{sec:fixed-obstruction} extends this invariance to the certificate.
\subsection{The dual metric}
\label{sec:prelim-dp}
\begin{definition}
\label{def:dp}
For $p\in\mathbb R^n$, define the representer in $\operatorname{span}(B)$ by
\[
d_p=BG^{-1}p,\qquad
\nu_B(p)=\|d_p\|_2=\sqrt{p^{\top}G^{-1}p}.
\]
\end{definition}
Multiplication by $B^{\top}$ gives $B^{\top}d_p=p$, hence
\begin{equation}
\label{eq:prelim-pairing}
\langle d_p,Bz\rangle=p^{\top}z.
\end{equation}
Since $B^{\top}(Ba)=Ga$, the representer is unique within
$\operatorname{span}(B)$. For integer $p$, it lies in the dual lattice
\[
\Lambda(B)^*:=\{d\in\operatorname{span}(B):
                 \langle d,Bz\rangle\in\mathbb Z\text{ for all }z\in\mathbb Z^n\}
               =BG^{-1}\mathbb Z^n.
\]
The integrality condition is $B^{\top}d\in\mathbb Z^n$.
The normal-design problem in Section~\ref{sec:design} therefore takes
place in the dual lattice~\cite{miccianciogoldwasser2002,cassels1997}.

\label{sec:prelim-svd}
We write $\sigma_1(B)\ge\cdots\ge\sigma_n(B)>0$ for the singular
values of $B$. Proposition~\ref{thm:pfirst} relates these values to
$\nu_B(p)$ and the final GSO length.

\subsection{Restricted search and computational conventions}
\label{sec:prelim-rsvp}
\begin{definition}[Restricted SVP and linear predicates]
\label{def:rsvp}
Given $B$, a predicate $\mathcal R$ and a radius $R>0$, bounded
restricted SVP asks for a nonzero $x\in\Lambda(B)$ with
$\|x\|_2\le R$, $\mathcal R(x)=1$, or a certificate of absence.
The exact unbounded variant minimizes the norm of a nonzero feasible
vector. A predicate is \emph{coefficient-linear} when
$\mathcal R(Bz)=1\iff p^{\top}z\in C$ for primitive $p\in\mathbb Z^n$
and $C\subseteq\mathbb Z$. Its exact objective is
\[
\min\{\|Bz\|_2:z\in\mathbb Z^n\setminus\{0\},\ p^{\top}z\in C\}.
\]
\end{definition}
We specialize the fixed-length setting of~\cite{wangxiaogu2025rsvp} and
add explicit nonzero-output and exact-failure semantics.
By~\eqref{eq:prelim-layer}, we may minimize $\|BWy+cBq\|_2$ over the
layer coordinates $c\in C$ and $y\in\mathbb Z^{n-1}$.
We require $(y,c)\ne(0,0)$, so the zero layer excludes $y=0$.
An empty minimum is $+\infty$.

For an ambient constraint $a^{\top}x\in I$, divide a nonzero integer
form $B^{\top}a$ by its content and rescale the allowed values.
If $B^{\top}a=0$, the condition is constant on the lattice.
The same normalization applies to a nonzero scalar multiple of a
primitive integer form. The coset decomposition requires such an
equivalent integer form.

\paragraph{Computational conventions.}
\label{sec:prelim-conv}
The geometric statements allow arbitrary real full-column-rank $B$.
The algorithms use rational $B$, integer $p,q$, and exactly
represented $R^2>0$. Input bit lengths include numerators,
denominators, and integer data.
We use the rank-one decomposition for lattice rank $n\ge2$.
For rank one, we can check the finite coefficient interval directly.
The set $C$ must support membership and listing its intersection with
finite integer intervals.
A basis change $B\mapsto BS$ requires
$p\mapsto S^{\top}p$ (Remark~\ref{prop:coordinate-covariance}).
Exact search uses terminating exact oracles and exact arithmetic or
certified outward bounds. The arithmetic cost, the bit lengths of the
operands, and the cost of processing $C$ are accounted for separately.

\section{Certified layer geometry}
\label{sec:rankone}

The integer form $p^{\top}z$ fixes the layers.
Its representer $d_p$ determines their Euclidean geometry and bounds
the possible indices inside a ball.

\subsection{Completion geometry}
Let $B$ have full column rank.
Choose $T=[W~q]\in\mathrm{GL}_n(\mathbb Z)$ compatible with primitive $p$. The ordered completed basis is
$BT=[BW~Bq]$. All distances below are taken in $\operatorname{span}(B)$.

\begin{proposition}[Rank-one completion and layer identities]
\label{thm:trinity}
Let $T=[W~q]\in\mathrm{GL}_n(\mathbb Z)$ be compatible with the
primitive normal $p$, and let $r_n$ be the last GSO length of
$BT=[BW~Bq]$. Then:
\begin{enumerate}[label=(\roman*)]
\item
\[
r_n
=
\operatorname{dist}(Bq,\operatorname{span}(BW))
=
\frac{1}{\nu_B(p)}.
\]

\item
\[
\det_{n-1}(\Lambda(BW))
=
\Delta_B\nu_B(p).
\]

\item For every $c\in\mathbb Z$,
\[
H_c
:=
\{x\in\operatorname{span}(B):
\langle d_p,x\rangle=c\},
\]
and
\[
\operatorname{dist}(H_c,H_0)
=
\frac{|c|}{\nu_B(p)}.
\]

\item If $x=Bz\in\Lambda(B)$ satisfies $\|x\|_2\le R$ and
$c=p^{\top}z$, then
\[
|c|
\le
\lfloor R\nu_B(p)\rfloor .
\]
\end{enumerate}
\end{proposition}
\begin{proof}
Compatibility gives
\[
d_p^{\top}BW=p^{\top}W=0,
\qquad
\langle d_p,Bq\rangle=p^{\top}q=1.
\]
Since $BW$ has rank $n-1$, its span is $H_0$. The distance formula
therefore gives
\[
r_n=\operatorname{dist}(Bq,H_0)=\frac{1}{\nu_B(p)},
\]
proving~(i). Unimodularity and the GSO product formula give
\[
\Delta_B=\det_{n-1}(\Lambda(BW))r_n,
\]
which proves~(ii).

The same pairing identity gives $H_c=cBq+H_0$. Thus
$\operatorname{dist}(H_c,H_0)=|c|/\nu_B(p)$, proving~(iii).
Finally, Cauchy--Schwarz gives
\[
|c|=|\langle d_p,x\rangle|
\le\nu_B(p)\|x\|_2\le R\nu_B(p).
\]
Taking the integer part proves~(iv).
\end{proof}

\subsection{Finite certified slicing}
\label{sec:certified}
We intersect the finite index interval with $C$.
This gives candidate layers, not a certificate that each layer contains
a lattice point in the ball.

\begin{definition}
\label{def:CR}

For $R>0$ and $C\subseteq\mathbb Z$, define
\[
\mathcal I_R(p)
:=
\{-\lfloor R\nu_B(p)\rfloor,\ldots,
   \lfloor R\nu_B(p)\rfloor\},
\]
and set
\[
C_R(p):=C\cap\mathcal I_R(p),
\qquad
W_R(p):=|\mathcal I_R(p)|
       =2\lfloor R\nu_B(p)\rfloor+1.
\]
We call $W_R(p)$ the certified interval width.
When $(B,p,C)$ is fixed, we abbreviate $C_R(p)$ to $C_R$.
\end{definition}

\begin{theorem}
\label{thm:exact-layers}
Fix a compatible completion
$T=[W~q]\in\mathrm{GL}_n(\mathbb Z)$ and $R>0$.
For each $c\in C_R(p)$, define
\[
\lambda_c :=
\begin{cases}
\lambda_1(\Lambda(BW)), & c=0,\\[1mm]
\operatorname{dist}(-cBq,\Lambda(BW)), & c\neq0.
\end{cases}
\]
Let
\[
\lambda_R:=\min_{c\in C_R(p)}\lambda_c,
\]
with the minimum of the empty set interpreted as $+\infty$.

Then the radius-$R$ restricted problem has a nonzero feasible vector
if and only if
\[
\lambda_R\le R.
\]
In that case, $\lambda_R$ is the minimum norm of a nonzero feasible
vector in the radius-$R$ ball.

If the radius-$R$ ball contains a global restricted minimizer, then
$\lambda_R$ is also the global minimum. A known nonzero feasible vector
$x_0$ supplies such a radius through $R=\|x_0\|_2$.
\end{theorem}
\begin{proof}
Since $T=[W~q]$ is unimodular, the map
\[
(y,c)\longmapsto Wy+cq
\]
is a bijection from $\mathbb Z^{n-1}\times\mathbb Z$ onto
$\mathbb Z^n$, and
\[
p^{\top}(Wy+cq)=c.
\]
Moreover,
\[
Wy+cq=0
\iff
(y,c)=(0,0).
\]

For $c=0$, nonzero SVP in $\Lambda(BW)$ gives the layer minimum.
For $c\neq0$,
\[
\min_{y\in\mathbb Z^{n-1}}\|BWy+cBq\|_2
=
\operatorname{dist}(-cBq,\Lambda(BW)).
\]
Thus $\lambda_c$ is exactly the minimum norm in layer $c$.

Proposition~\ref{thm:trinity}(iv) puts every feasible ball vector in
a layer indexed by $C_R(p)$. Such a layer contributes a feasible
vector exactly when $\lambda_c\le R$.
The restricted ball is therefore nonempty exactly when
\[
\lambda_R\le R,
\]
and in that case its minimum norm is $\lambda_R$.

Finally, if $R$ is at least the global restricted minimum $\lambda^\star$,
a global minimizer lies in the radius-$R$ ball. Therefore
\[
\lambda_R\le \lambda^\star.
\]
Since every vector realizing $\lambda_R$ is globally feasible,
$\lambda^\star\le\lambda_R$. Hence
\[
\lambda_R=\lambda^\star.
\]
\end{proof}

Let $T_{\mathrm{SVP}}(n-1)$ and $T_{\mathrm{CVP}}(n-1)$ bound
the required inner-call costs. Their total work satisfies
\begin{equation}
\label{eq:cost-layers}
T_{\mathrm{cert}}(R)
\le
\mathbf 1_{\{0\in C_R\}}T_{\mathrm{SVP}}(n-1)
+|C_R\setminus\{0\}|\,T_{\mathrm{CVP}}(n-1).
\end{equation}
The quantity $|C_R\setminus\{0\}|\le2\lfloor R\nu_B(p)\rfloor$
counts candidate nonzero layers. Individual call costs may differ.
Completion, index generation, reduction, and certification add separate
costs. Appendix~\ref{app:search-interfaces} describes sign reuse.

A generate-then-filter comparison must also include the cost of
producing the list and testing its entries.

\subsection{Application: Kannan embedding and predicate transport}
\label{sec:kannan-application}
Kannan embedding provides a concrete fixed-normal instance of this
geometry~\cite{kannan1987minkowski,miccianciogoldwasser2002}.
Write $d_0$ for the original dimension and $d=d_0+1$ for the
embedding dimension. For the basis below, an integer vector has the form
\[
B_M\binom{y}{c}=\binom{B_0y-ct}{cM}.
\]
The layer $c=0$ contains vectors of the original lattice and no target
term. The layers $c=1$ and $c=-1$ encode target approximation up to sign.

\begin{proposition}
\label{app:kannan}
Let $B_0\in\mathbb R^{d_0\times d_0}$ be invertible,
$t\in\mathbb R^{d_0}$, and $M>0$. For
\[
B_M=\begin{pmatrix}B_0&-t\\0&M\end{pmatrix},\qquad
G_M=B_M^{\top}B_M,\qquad p=e_{d_0+1},
\]
one has $d_p=(0,M^{-1})^{\top}$, $\nu_{B_M}(p)=1/M$,
$r_{d_0+1}=M$ for a kernel-first completion, and
\[
W_R(p)=2\lfloor R/M\rfloor+1.
\]
\end{proposition}
\begin{proof}
The vector $(0,M^{-1})^{\top}$ is the unique solution of
$B_M^{\top}d=p$, so $d=B_MG_M^{-1}p$. Apply Proposition~\ref{thm:trinity}.
\end{proof}

For $B_{\mathrm{red}}=B_MS$, the original coefficient vector is
$Sz_{\mathrm{red}}$. The transported normal
$p_{\mathrm{red}}=S^{\top}e_d$ therefore represents the same predicate.
The coefficient can involve several enumeration levels.
Section~\ref{sec:algs} tests it directly in the current GSO basis. 

\subsection{Normal length and certified geometry}
\label{sec:pfirst}
The normal length controls both the final GSO scale and the certified
layer range.

\begin{proposition}
\label{thm:pfirst}
For fixed full-column-rank $B$ and primitive $p$, let $r_n$ denote
the final GSO length of a compatible kernel-first completion $BT$. Then
\begin{equation}
\label{eq:nu-eigs}
\frac{\|p\|_2}{\sigma_1(B)}
\le\nu_B(p)
\le\frac{\|p\|_2}{\sigma_n(B)},
\end{equation}
and therefore
\begin{equation}
\label{eq:rn-eigs}
\frac{\sigma_n(B)}{\|p\|_2}
\le r_n
\le\frac{\sigma_1(B)}{\|p\|_2}.
\end{equation}
In particular, along any sequence of primitives $p_k$ with
$\|p_k\|_2\to\infty$,
\[
r_n(T_k)=\Theta\bigl(\|p_k\|_2^{-1}\bigr),\qquad
\lfloor R\,\nu_B(p_k)\rfloor=\Theta\bigl(\|p_k\|_2\bigr)
\]
for each fixed radius $R>0$, where $T_k$ is any compatible
kernel-first completion for $p_k$.

\end{proposition}
\begin{proof}
The eigenvalues of $G^{-1}$ are $\sigma_i(B)^{-2}$, so the Rayleigh
quotient bounds give \eqref{eq:nu-eigs}.
Proposition~\ref{thm:trinity}(i) then gives
$r_n=1/\nu_B(p)$ and \eqref{eq:rn-eigs}.
For fixed $B$, these bounds imply
$\nu_B(p_k)=\Theta(\|p_k\|_2)$ and
$r_n(T_k)=\Theta(\|p_k\|_2^{-1})$.
For fixed $R>0$, $R\nu_B(p_k)\to\infty$, so
$\lfloor R\nu_B(p_k)\rfloor\sim R\nu_B(p_k)$.
This proves the remaining asymptotic statement. The constants depend
only on $B$ and, for the layer range, $R$.
\end{proof}

\subsection{Several linear predicates}
\label{sec:rankk}

Several linear restrictions produce a vector of layer indices.
Their joint radius certificate is a coupled ellipsoid.
Appendix~\ref{app:rank-k} proves the completion and geometric results
used below.

Let $P\in\mathbb Z^{n\times k}$ have rank $k$, where $1\le k<n$, and set
\[
c=P^{\top}z,
\qquad
\Lambda_P
=
\{Bz:z\in\mathbb Z^n,\ P^{\top}z=0\}.
\]
We call $P$ primitive if
\[
P^{\top}\mathbb Z^n=\mathbb Z^k.
\]
In this case there exists a compatible completion
\[
U=[W~Q]\in\mathrm{GL}_n(\mathbb Z),
\qquad
P^{\top}W=0,
\qquad
P^{\top}Q=I_k,
\]
and every $z\in\mathbb Z^n$ has the unique decomposition
\[
z=Wy+Qc,
\qquad
y\in\mathbb Z^{n-k}.
\]

\begin{theorem}
\label{thm:rank-k-representer-identity}

For $D_P=BG^{-1}P$ and $H_P=D_P^{\top}D_P=P^{\top}G^{-1}P\succ0$,
\[
D_P^{\top}Bz=P^{\top}z\quad(z\in\mathbb R^n),\qquad
\operatorname{span}(D_P)=\bigl(B\ker(P^{\top})\bigr)^\perp
\cap\operatorname{span}(B).
\]
For $c\in\mathbb R^k$, the unique minimum-norm point in
$\operatorname{span}(B)$ satisfying $D_P^{\top}x=c$ is
\[
x_c=D_PH_P^{-1}c,\qquad \|x_c\|_2^2=c^{\top}H_P^{-1}c.
\]
Every lattice vector $x=Bz\in\Lambda(B)$ with $\|x\|_2\le R$ has
$P^{\top}z$ in
\[
 C_R(P):=P^{\top}\mathbb Z^n\cap E_R(P),\qquad
E_R(P):=\{c\in\mathbb R^k:c^{\top}H_P^{-1}c\le R^2\}.
\]

\end{theorem}

\begin{corollary}
\label{cor:rank-k-finite-certified-layers}
Let $C\subseteq\mathbb Z^k$ and define
\[
C_R(P;C):=C\cap C_R(P).
\]
For primitive $P$ and a compatible completion $U=[W~Q]$, each
certified fiber has the form
\[
BW\mathbb Z^{n-k}+BQc,
\qquad c\in C_R(P;C).
\]
Hence exact restricted search reduces to nonzero SVP in
$BW\mathbb Z^{n-k}$ for $c=0$, and to rank-$(n-k)$
CVP for each $c\neq0$.
\end{corollary}
\begin{proof}
The decomposition $z=Wy+Qc$ is bijective. Thus fixing $c$ leaves
\[
Bz=BWy+BQc.
\]
For $c=0$, exclude $y=0$. For $c\neq0$, minimizing over $y$ gives
CVP.
\end{proof}

\begin{theorem}[Rank-$k$ completion identities]
\label{thm:rank-k-completion-geometry-trinity}
Let $P$ be primitive and let
$U=[W~Q]\in\mathrm{GL}_n(\mathbb Z)$ be a compatible kernel-first
completion. Write $r_1,\ldots,r_n$ for the GSO lengths of
$BU=[BW~BQ]$, and set
\[
\tau_B(P):=\sqrt{\det H_P}.
\]
Then
\begin{align}
\operatorname{vol}_k(E_R(P))
&=\omega_kR^k\tau_B(P), \label{eq:rank-k-volume}\\
\det_{n-k}(\Lambda_P)
&=\Delta_B\tau_B(P), \label{eq:rank-k-kernel-covolume}\\
\prod_{i=n-k+1}^{n}r_i
&=\tau_B(P)^{-1}, \label{eq:rank-k-terminal-product}
\end{align}
where $\omega_k$ is the volume of the Euclidean unit $k$-ball.
Multiplying the last two identities gives
\[
\det_{n-k}(\Lambda_P)\prod_{i=n-k+1}^{n}r_i=\Delta_B.
\]
\end{theorem}
A proof is given in Appendix~\ref{app:rank-k}.

\section{Completion invariance and normal design}
\label{sec:design}
For fixed $B$, the certificate depends on $p$ through $\nu_B(p)$.
Before minimizing this dual length, we distinguish completion choices
from changes to the prescribed predicate.

\subsection{Two design regimes}
\label{sec:regimes}

\paragraph{Prescribed normal.}
\label{def:fixed-p}
The instance specifies a primitive $p$ and the condition $p^{\top}z\in C$.
For example, a distinguished coefficient in a Kannan embedding fixes
$p=e_j$. We may then choose only a compatible completion.

\paragraph{Genuinely variable normal.}
\label{def:var-p}
We may choose the normal if the task leaves the slicing direction free.
For a prescribed feasible set, a new normal must define the same set.
The condition $p^{\top}q=1$ ensures compatibility with the column $q$.
It does not establish predicate equivalence.

\subsection{Fixed-normal certification boundary}
\label{sec:fixed-obstruction}

\begin{corollary}
\label{thm:obstruction}
Fix $B$, a primitive $p$, $C\subseteq\mathbb Z$, and $R>0$.
For every compatible completion $T=[W~q]$,
\[
d_p,\qquad
\nu_B(p),\qquad
r_n=\nu_B(p)^{-1},
\qquad
\Lambda_c(B,p)
\]
are independent of $T$. The certified set $C_R(p)$ and its width
$W_R(p)$ therefore remain unchanged.
\end{corollary}

\begin{proof}
Apply Proposition~\ref{thm:trinity} and use
\[
\Lambda_c(B,p)=\{Bz:z\in\mathbb Z^n,\ p^{\top}z=c\}.
\]
\end{proof}

\begin{remark}
\label{prop:coordinate-covariance}
Let $S\in\mathrm{GL}_n(\mathbb Z)$, $B'=BS$, and $p'=S^{\top}p$.
For $z=Sz'$ one has $Bz=B'z'$ and $p^{\top}z=p'^{\top}z'$. Moreover,
\begin{equation}
\label{eq:coordinate-covariance}
G'=S^{\top}GS,\qquad d_{B',p'}=d_{B,p},\qquad
\nu_{B'}(p')=\nu_B(p),
\end{equation}
since
\[
BS(S^{\top}GS)^{-1}S^{\top}p=BG^{-1}p.
\]
This transport preserves the certified set at a fixed radius.
With $q'=S^{-1}q$ and $W'=S^{-1}W$, we also have
$B'[W'~q']=B[W~q]$.
\end{remark}

\begin{proposition}
\label{prop:finite-predicate-rigidity}
Let $p,p'\in\mathbb Z^n$ be primitive and let $C,C'\subset\mathbb Z$
be nonempty finite sets. If
\[
\{z\in\mathbb Z^n:p^{\top}z\in C\}
=
\{z\in\mathbb Z^n:p'^{\top}z\in C'\},
\]
then $p'=\varepsilon p$ and $C'=\varepsilon C$ for
$\varepsilon\in\{-1,1\}$. The conclusion also holds after excluding
the origin from both sets when $n\ge2$.
\end{proposition}
\begin{proof}
Choose a feasible $z_0$. For every $u\in K_p$ and $t\in\mathbb Z$,
\[
p^{\top}(z_0+tu)=p^{\top}z_0\in C.
\]
Equality of the feasible sets gives
\[
p'^{\top}(z_0+tu)
=
p'^{\top}z_0+t\,p'^{\top}u
\in C'
\qquad (t\in\mathbb Z).
\]
Finiteness of $C'$ implies
$
p'^{\top}u=0, \forall u\in K_p.
$
Therefore
$
K_p\subseteq\ker(p'^{\top}).
$
Since
\[
\operatorname{span}_{\mathbb R}(K_p)=\ker(p^{\top}),
\qquad
\dim\ker(p^{\top})=\dim\ker(p'^{\top})=n-1,
\]
we obtain
\[
\ker(p^{\top})=\ker(p'^{\top}),
\qquad
p'=\alpha p
\]
for some $\alpha\in\mathbb R$. Choose $q\in\mathbb Z^n$ with
$p^{\top}q=1$. Then
\[
\alpha
=
\alpha p^{\top}q
=
p'^{\top}q
\in\mathbb Z.
\]
Primitivity of $p'$ forces
$
\alpha\in\{-1,1\}.
$
Surjectivity gives $p^{\top}\mathbb Z^n=\mathbb Z$. Hence,
$\forall c\in\mathbb Z$,
\[
c\in C
\iff
\alpha c\in C'.
\]
Thus $C'=\alpha C$, completing the first claim.

If we exclude the origin and $n\ge2$, the argument still applies.
We omit at most one value of $t$ with $z_0+tu=0$.
Finally,
$
K_p\setminus\{0\}\neq\varnothing,
$
so
\[
0\in C
\iff
\exists\,z\in K_p\setminus\{0\}\text{ feasible}
\iff
0\in C'.
\]
\end{proof}

\subsection{Optimization when the normal may vary}
\label{sec:legal-p}

Fix a primitive completion column $q$ and vary its compatible normal.

Fix $p_0\in\mathbb Z^n$ with $p_0^{\top}q=1$. Then
\[
\mathcal A_q
:=
\{p\in\mathbb Z^n:p^{\top}q=1\}
=
p_0+K_q,
\qquad
K_q:=\{u\in\mathbb Z^n:u^{\top}q=0\}.
\]

\begin{theorem}
\label{thm:affine-cvp}
Let $B$ have full column rank and let $q\in\mathbb Z^n$ be primitive.
Choose $p_0\in\mathbb Z^n$ with $p_0^{\top}q=1$.
A normal $p\in\mathcal{A}_q$ minimizes $\nu_B(p)$ over the full affine
family if and only if $d_p=BG^{-1}p$ is closest to the origin in
\begin{equation}
\label{eq:aff-d}
d_{p_0}+\mathcal{M}_q,
\qquad
\mathcal{M}_q
=\bigl\{BG^{-1}u:u\in K_q\bigr\}.
\end{equation}
Equivalently, $BG^{-1}u^\star\in\mathcal M_q$ is closest to
$-d_{p_0}$ for some $u^\star\in K_q$. Then
$p^\star=p_0+u^\star$ is an optimal normal.
\end{theorem}

\begin{proof}
Let $H\in\mathbb Z^{n\times(n-1)}$ be a basis of $K_q$.
Every $p\in\mathcal A_q$ has a unique representation $p=p_0+Hy$.
With $A=BG^{-1}H$, we obtain
\[
\min_{p\in\mathcal A_q}\nu_B(p)
=\min_{y\in\mathbb Z^{n-1}}\|d_{p_0}+Ay\|_2
=\operatorname{dist}(-d_{p_0},\mathcal M_q).
\]
The matrix $A$ has rank $n-1$, so $\mathcal M_q=A\mathbb Z^{n-1}$
is a lattice and meets every bounded set in finitely many points.
A closest vector therefore exists and yields an optimal normal.
\end{proof}

\subsection{Certified-width approximation transfer}
\label{sec:design-transfer}

\begin{corollary}
\label{thm:transfer}
Let $B$ have full column rank and let $q$ be primitive. Suppose $p^\star$
minimizes $\nu_B$ over $\mathcal A_q$. Let $p\in\mathcal A_q$
satisfy $\nu_B(p)\le\gamma\nu_B(p^\star)$ for some $\gamma\ge1$.
For every $R>0$,
\begin{equation}
\label{eq:width-full-transfer}
W_R(p)\le 2\lfloor\gamma R\nu_B(p^\star)\rfloor+1.
\end{equation}
With $B,q,p,p^\star,\gamma$ fixed,
\begin{equation}
\label{eq:width-asymptotic-transfer}
\limsup_{R\to\infty}\frac{W_R(p)}{W_R(p^\star)}\le\gamma.
\end{equation}
This bounds neither occupied-layer counts nor layer-solving costs.
\end{corollary}
\begin{proof}
Monotonicity gives
$\lfloor R\nu_B(p)\rfloor\le\lfloor\gamma R\nu_B(p^\star)\rfloor$.
Substitute this inequality into
$W_R(p)=2\lfloor R\nu_B(p)\rfloor+1$ to obtain
\eqref{eq:width-full-transfer}.
Finally, $W_R(p)=2R\nu_B(p)+O(1)$ and $\nu_B(p^\star)>0$.
The limiting ratio is therefore $\nu_B(p)/\nu_B(p^\star)\le\gamma$.
\end{proof}

Appendix~\ref{app:other-approximation-relations} derives the height,
covolume, and gap bounds from the same hypothesis.
Proposition~\ref{prop:width-tightness} proves tightness of the factor
$\gamma$ in dimension two.

\section{Safe predicate pruning in enumeration}
\label{sec:algs}
We now condition the global certificate from
Section~\ref{sec:rankone} on the suffix fixed by enumeration.
This gives a predicate test in the current ordered basis.

\subsection{Node state and the continuous predicate interval}
\label{sec:single-tree}

Let $U_\mu$ be unit upper triangular with
$(U_\mu)_{ij}=\mu_{j,i}$ for $i<j$, so that
\[
G
=
U_\mu^{\top}
\operatorname{diag}(r_1^2,\ldots,r_n^2)
U_\mu.
\]
Set
\[
\eta:=U_\mu^{-\top}p,
\qquad
\alpha_j:=\sum_{i=1}^{j}\frac{\eta_i^2}{r_i^2},
\qquad
\omega:=U_\mu z.
\]
At a node with fixed suffix
$v=(z_{j+1},\ldots,z_n)$, define
\[
\ell_{j+1}:=\sum_{i>j}r_i^2\omega_i^2,
\qquad
m_j:=\sum_{i>j}\eta_i\omega_i.
\]
\begin{theorem}[Exact continuous predicate interval]
\label{thm:gso-predicate-recurrence}
If $\ell_{j+1}\le R^2$, the values of $p^{\top}z$ over real
prefixes satisfying $\|Bz\|_2\le R$ form exactly the interval
\begin{equation}
\label{eq:gso-real-interval}
J_v(R)
=
\left[
m_j-\sqrt{(R^2-\ell_{j+1})\alpha_j},
\;
m_j+\sqrt{(R^2-\ell_{j+1})\alpha_j}
\right].
\end{equation}
If $\ell_{j+1}>R^2$, no real ball-feasible completion exists.
\end{theorem}
\begin{proof}
Since $\omega=U_\mu z$ and
$\eta=U_\mu^{-\top}p$,
\[
\|Bz\|_2^2
=
\sum_{i=1}^{n}r_i^2\omega_i^2,
\qquad
p^{\top}z
=
\eta^{\top}\omega
=
m_j+\sum_{i=1}^{j}\eta_i\omega_i .
\]
Since $U_\mu$ is unit upper triangular, fixing $z_{j+1:n}$ makes
$z_{1:j}\mapsto\omega_{1:j}$ an affine bijection over $\mathbb R^j$.
For $\ell_{j+1}\le R^2$, set $\rho_j^2=R^2-\ell_{j+1}$,
$y_i=r_i\omega_i$, and $a_i=\eta_i/r_i$. Then
\[
\|y\|_2^2\le\rho_j^2,\qquad
p^{\top}z-m_j=a^{\top}y,\qquad
\|a\|_2^2=\alpha_j.
\]
Hence
\[
-\rho_j\sqrt{\alpha_j}
\le
a^{\top}y
\le
\rho_j\sqrt{\alpha_j},
\]
with both extrema attained when $\rho_j\alpha_j>0$.
If $\rho_j=0$ or $\alpha_j=0$, the interval is a singleton.
This proves
\eqref{eq:gso-real-interval}.

\end{proof}

At the root, $\alpha_n=\nu_B(p)^2$, so
\eqref{eq:gso-real-interval} gives $[-R\nu_B(p),R\nu_B(p)]$.
Appendix~\ref{app:gram-interval}
gives an equivalent Schur-complement derivation.

\subsection{Integer congruence filtering}
\label{subsec:integer-congruence}

Integer completions also satisfy a congruence condition. Define
\[
s_j:=\sum_{i>j}p_i z_i,
\qquad
g_j:=\gcd(p_1,\ldots,p_j),
\]
with $g_0=0$ and $0\mathbb Z:=\{0\}$.

\begin{corollary}
\label{cor:gso-congruence}
Suppose $\ell_{j+1}\le R^2$ and $0\le R\le R_0$.
Every feasible integer descendant has its predicate value in
\begin{equation}
\label{eq:arithmetic-candidate-set}
 \mathcal A_v(R)=
 \left\{c\in C_{R_0}(p):
 (c-m_j)^2\le(R^2-\ell_{j+1})\alpha_j,
 \quad c-s_j\in g_j\mathbb Z\right\},
\end{equation}
where $C_{R_0}(p)$ is the initial certified set.
Hence $\mathcal A_v(R)=\varnothing$ safely rejects the node.
Nonemptiness does not guarantee an integer completion inside the ball.
\end{corollary}
\begin{proof}
For an integer descendant with the prescribed suffix, put $c=p^{\top}z$.
Theorem~\ref{thm:gso-predicate-recurrence} gives the continuous condition
in \eqref{eq:arithmetic-candidate-set}. The same $c$ satisfies
\[
 c-s_j=\sum_{i=1}^{j}p_i z_i
 \in p_1\mathbb Z+\cdots+p_j\mathbb Z
 =g_j\mathbb Z.
\]
B\'ezout's identity gives the last equality. An empty or all-zero
prefix gives $0\mathbb Z=\{0\}$. Thus the implementation tests
\[
 c-s_j\in g_j\mathbb Z
 \quad\Longleftrightarrow\quad
 \begin{cases}
   g_j\mid(c-s_j),&g_j>0,\\
   c=s_j,&g_j=0.
 \end{cases}
\]
Since $R\le R_0$, the global certificate also gives $c\in C_{R_0}(p)$.
Hence $c\in\mathcal A_v(R)$, so an empty $\mathcal A_v(R)$ excludes
every feasible descendant.
\end{proof}

\begin{figure}[!htbp]
\centering
\includegraphics[width=\linewidth]{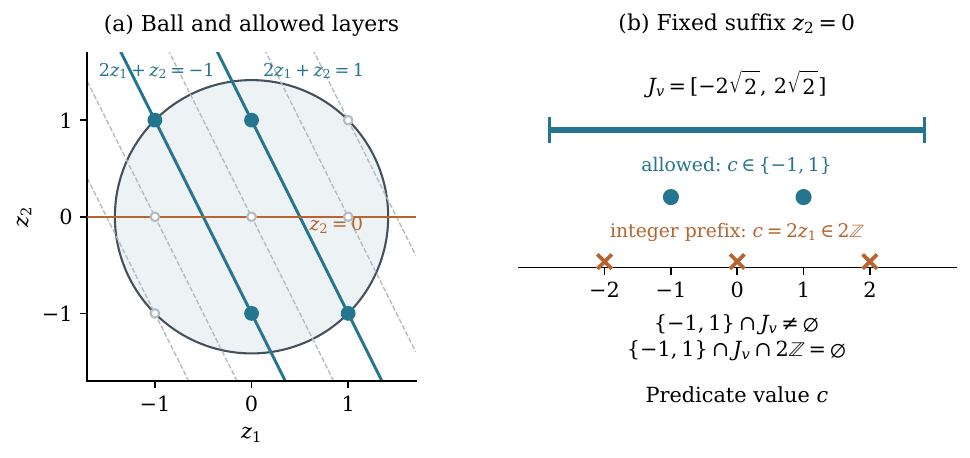}
\caption{Exact geometry of the two-dimensional example.
Blue lines and points satisfy the predicate. The orange suffix
\(z_2=0\) passes the continuous test, but its integer values are even.}
\label{fig:exact-geometry}
\end{figure}

\paragraph{A two-dimensional example.}
Take \(B=I_2\), \(p=(2,1)^\top\), \(C=\{-1,1\}\), and \(R^2=2\).
At the suffix \(z_2=0\), the continuous interval contains both allowed
values, but the integer prefix contributes only even values.
Figure~\ref{fig:exact-geometry} shows this distinction.
The gcd test rejects the suffix and omits its three leaves.
The two rules make $13$ and $10$ visits, respectively, counting the root
and rejected nodes. Both searches return the
same four feasible vectors.

\subsection{Predicate-aware enumeration}
\label{subsec:pruning-scope}
Algorithm~\ref{alg:single-tree} uses the conjunction in
\eqref{eq:arithmetic-candidate-set}. The continuous-only variant replaces
$\mathcal A_v(R)$ in the rejection test by
$C_{R_0}(p)\cap J_v(R)$. Appendix~\ref{app:box-interval} gives an
optional coordinate-box refinement. 

\begin{algorithm}[!htbp]
\caption{Predicate-aware enumeration in the current basis}
\label{alg:single-tree}
\normalsize
\begin{algorithmic}[1]
\Require $B,p,C$, initial $R_0^2>0$, certified GSO data,
         and output mode as above.
\Procedure{Search}{$k,\ell_{k+1},m_k,s_k$}
  \If{interrupted}
    \State Abort the entire traversal with $\mathsf{Unknown}$.
  \EndIf
  \If{$\ell_{k+1}>R^2$}
    \State \Return
  \EndIf
  \If{$k=0$}
    \If{$z\ne0$, $p^{\top}z\in C$, and $z^{\top}Gz\le R^2$}
      \State \Call{Record}{$Bz$}
    \EndIf
    \State \Return
  \EndIf
  \State $v\gets(z_{k+1},\ldots,z_n)$.
  \If{$\mathcal A_v(R)=\varnothing$}
    \State \Return
  \EndIf
  \ForAll{radius-admitted $z_k$ in Schnorr--Euchner order}
    \State $\omega_k\gets z_k+\sum_{j>k}\mu_{j,k}z_j$.
    \If{$\ell_{k+1}+r_k^2\omega_k^2\le R^2$}
      \State \Call{Search}{$k-1,\ell_{k+1}+r_k^2\omega_k^2,
                      m_k+\eta_k\omega_k,s_k+p_kz_k$}
    \EndIf
  \EndFor
\EndProcedure
\end{algorithmic}
\end{algorithm}

\paragraph{Initialization and shared state.}
Precompute $C_{R_0}(p)$, $\eta$, $(\alpha_k)$, and $(g_k)$
as above. Initialize
\[
 R^2=R_0^2,\qquad
 \mathcal L=\varnothing,\qquad
 \widehat x=\bot,
\]
where $\bot$ denotes an absent incumbent. Start with
$\mathsf{Search}(n,0,0,0)$.
Recursive arguments and temporary variables are local to each call.
The active squared radius $R^2$, the output set $\mathcal L$,
the incumbent $\widehat x$, and the coefficient path $z$ are shared.

For a verified nonzero feasible vector $x$ satisfying
$\|x\|_2^2\le R^2$, define the output-update operation
\[
\mathsf{Record}(x):\quad
\begin{cases}
\mathcal L\gets\mathcal L\cup\{x\},
  & \mathsf{List},\\[1mm]
(\widehat x,R^2)\gets(x,\|x\|_2^2),
  & \mathsf{Minimum},\quad
    \widehat x=\bot
    \ \text{or}\
    \|x\|_2^2<\|\widehat x\|_2^2.
\end{cases}
\]
Otherwise, leave the output state unchanged. Accept the first feasible
vector even when its norm equals $R_0$.

\paragraph{Traversal conventions.}
At a nonleaf, generate each integer satisfying
\[
 r_k^2
 \left(z_k+\sum_{j>k}\mu_{j,k}z_j\right)^2
 \le R^2-\ell_{k+1}
\]
once, using the radius at loop entry. Visit integers in nondecreasing
distance from $-\sum_{j>k}\mu_{j,k}z_j$, with a fixed tie rule.
Search both signs. Before descending, test the child against the current
shared radius. Apply the same active-radius check at each leaf.
Backtracking restores the coefficient path and local states.
It preserves accepted outputs and feasible-incumbent radius updates.

\paragraph{Return semantics and arithmetic.}
After exhaustive traversal, $\mathsf{List}$ returns a nonempty
$\mathcal L$. The $\mathsf{Minimum}$ mode returns an existing incumbent
$\widehat x$. If the corresponding result is absent, return
$\mathsf{NoSolutionWithinRadius}$.
On interruption, return $\mathsf{Unknown}$, optionally with verified
partial output. This output certifies neither completeness nor optimality.

Use exact comparisons or certified bounds. Retain a branch whenever
a comparison is inconclusive. Check leaf feasibility, active-ball
membership, and incumbent improvements exactly. Use rational fallback
when needed. Set $R^2$ to the incumbent's exact squared norm.

\begin{proposition}[Correctness of predicate-aware enumeration]
\label{prop:single-tree-pruning}
Under these arithmetic conventions, an exhaustive run of
Algorithm~\ref{alg:single-tree} has the following guarantees.
The $\mathsf{List}$ mode collects exactly
\[
\mathcal L_{R_0}
=
\{Bz:
z\in\mathbb Z^n\setminus\{0\},\
z^{\top}Gz\le R_0^2,\
p^{\top}z\in C\}.
\]
In $\mathsf{Minimum}$ mode, it returns a minimum-norm element of
$\mathcal L_{R_0}$ whenever this set is nonempty. If
$\mathcal L_{R_0}=\varnothing$, it returns
$\mathsf{NoSolutionWithinRadius}$.
\end{proposition}

\begin{proof}
Let $Bz$ be feasible at the current radius $R$.
By Corollary~\ref{cor:gso-congruence}, its predicate value belongs to
$\mathcal A_v(R)$ at every suffix $v$ on its path. Hence no safe
predicate test removes that path while $z^{\top}Gz\le R^2$.

In $\mathsf{List}$ mode, $R=R_0$ throughout. Exhaustive traversal and
exact leaf verification therefore collect exactly $\mathcal L_{R_0}$.

For $\mathsf{Minimum}$ mode, let $x^\star$ be a minimum-norm element of
$\mathcal L_{R_0}$. Every accepted incumbent $\widehat x$ is feasible,
so
\[
\|x^\star\|_2^2
\le
\|\widehat x\|_2^2
=
R^2
\le
R_0^2.
\]
Thus the path to $x^\star$ remains radius-admissible until it is visited.
The final incumbent therefore has norm $\|x^\star\|_2$.

If $\mathcal L_{R_0}=\varnothing$, exact leaf verification accepts no
vector. The prescribed no-solution return follows.
\end{proof}

\paragraph{Cost of the predicate test.}
Given the GSO data, compute $\eta$ and $(\alpha_k)$ in
$O(n^2)$ rational arithmetic operations. Precompute the prefix gcds
$(g_k)$ separately. Once $\omega_k$ is available, each edge needs
$O(1)$ additional predicate-state updates.
At each node, test at most $|C_{R_0}(p)|$ candidate values by squared
comparisons and, if enabled, divisibility. The test uses no matrix
inversion or square root. These counts concern arithmetic operations.

\begin{remark}[Node accounting]
\label{thm:pruning-frontier}
Fix the ordered basis, radius, and child order, and let $\mathcal T$ be
the exhaustive baseline tree. In an exhaustive traversal using only
safe pruning, let $\mathcal V$ be the visited nodes and let
$\mathcal F\subseteq\mathcal V$ contain those rejected before generating
children. Every unvisited node has a unique first rejected ancestor.
Thus, writing $\mathcal T(v)$ for the subtree rooted at $v$,
\begin{equation}
\label{eq:frontier-saved-nodes}
|\mathcal T|-|\mathcal V|
=
\sum_{v\in\mathcal F}\bigl(|\mathcal T(v)|-1\bigr).
\end{equation}
\end{remark}

\subsection{Application interface in a reduced basis}
\label{sec:application-interface}

Suppose an application supplies $(B,p,C)$ and a decoding map.
For a unimodular reduction $S$, use
Remark~\ref{prop:coordinate-covariance} to set
$(B',p')=(BS,S^{\top}p)$ and run
Algorithm~\ref{alg:single-tree} on $(B',p',C)$.
If decoding needs a coefficient witness, retain $z'$ with $B'z'$,
recover $z=Sz'$, and apply the decoder.

For the Kannan embedding of Section~\ref{sec:kannan-application},
write $Sz'=\binom{y}{c}$ with $c\in\{-1,1\}$.
The corresponding CVP candidate is $cB_0y$, since
$\|cB_0y-t\|_2=\|B_0y-ct\|_2$.

\section{Experimental validation}
\label{sec:experiments}

\subsection{Setup and correctness validation}
\label{sec:exp-setup}

We generate Kannan embeddings as in Section~\ref{sec:kannan-application}.
The body basis $B_0$ is upper triangular with diagonal entries $3$.
Each strict upper entry is independent and uniform in $\{-1,0,1\}$,
and each target coordinate is an independent uniform sign.
The original normal is $p=e_n$, with $n=d_0+1$, and $C=\{-1,1\}$.
For the paired check, we fix $d_0=3$, $M=2$, and $R_0^2=14$.
We retain $50$ distinct ordered $(B_0,t)$ inputs by examining seeds
in ascending order from $20261122$ and discarding duplicates.
The archive records every accepted and discarded seed.

We apply LLL directly and after a unimodular scramble, with
$\delta=0.99$ in both branches. Each scramble applies $4n$ random
column additions with coefficients uniform in $\{-2,-1,1,2\}$.
For a scramble matrix $U$ and the row transform $A$ returned by LLL,
the full transform is $S=UA^{\top}$ in $B'=B_MS$.
We transport the predicate by Remark~\ref{prop:coordinate-covariance}.
We check the basis identity, unimodularity, primitivity of $p'$, and
$p'^{\top}(B'^{\top}B')^{-1}p'=1/M^2$.

Complete outputs are checked against an independent exhaustive grid. From
$z^\top Gz\le R_0^2$,
\[
|z_i|
\le
\left\lfloor
\sqrt{R_0^2(G^{-1})_{ii}}
\right\rfloor .
\]
The grid enumerates this finite box and checks nonzeroness, norm, and
predicate membership. It uses neither the GSO recursion nor predicate
pruning. Before comparing outputs, we convert them to the original
coefficient coordinates.

\subsection{Predicate transport and node-local pruning}
\label{sec:exp-pruning}

\paragraph{Transported-predicate structure.}
We select $20$ distinct $(B_0,t)$ inputs at each $d_0\in\{3,5,7,9\}$ and reuse them across
$M\in\{1,2,3,4,6,8\}$.
This gives $480$ parameterized embeddings from $80$ body--target inputs.
The $d_0=3$ sources are the first $20$ inputs of the paired check.
Table~\ref{tab:transport-regimes} reports the support after direct LLL.
These frequencies describe the chosen generator and ordered bases.

\begin{table}[!htbp]
\centering
\caption{Transported normals with support greater than one after direct
LLL. Each entry combines $20$ source inputs at each of four body dimensions.
The sources are reused across embedding factors.}
\label{tab:transport-regimes}
\begin{tabular}{c|rrrrrr}
\hline
$M$ & $1$ & $2$ & $3$ & $4$ & $6$ & $8$ \\
\hline
$|\operatorname{supp}(p')|>1$
& $80/80$ & $63/80$ & $0/80$ & $0/80$ & $0/80$ & $0/80$ \\
\hline
\end{tabular}
\end{table}

\paragraph{Paired enumeration check.}
For each reduced basis in the $M=2$ check, we exhaust fixed-radius
List mode under three rules with the same ordered basis and child order.
\emph{Leaf} uses standard norm bounds and tests the predicate at
complete vectors, following enumeration with
predicate~\cite{albrechtheninger2021predicate}.
\emph{Interval} adds Theorem~\ref{thm:gso-predicate-recurrence}.
\emph{Interval+gcd} also applies Corollary~\ref{cor:gso-congruence},
requiring the same candidate value to satisfy both tests.
All variants use our exact-arithmetic reference implementation.

All $300$ searches agree with the independent original-coordinate grid.
We also check the continuous interval and prefix congruence along the path of every vector in the independent reference set,
including its root and leaf.
The $100$ basis branches give $6220$ such suffix checks.
Table~\ref{tab:verified-gso-M2} reports the node statistics.

\begin{table}[t]
\centering
\normalsize
\setlength{\tabcolsep}{5pt}
\caption{Fixed-radius enumeration for $M=2$, $R_0^2=14$, and $50$
selected source inputs. Node triples follow the order
\emph{Leaf}/\emph{Interval}/\emph{Interval+gcd}.}
\label{tab:verified-gso-M2}
\begin{tabular}{lcc}
\hline
Statistic & LLL & Scramble+LLL \\
\hline
Grid-verified three-rule groups & $50/50$ & $50/50$ \\
Predicate support $>1$ & $42/50$ & $45/50$ \\
Strict interval reduction & $38/50$ & $38/50$ \\
Strict interval reduction, support $>1$ & $38/42$ & $38/45$ \\
Additional gcd reduction & $0/50$ & $0/50$ \\
Total node triple & $2388/2276/2276$ & $2388/2264/2264$ \\
Median node triple & $47/45/45$ & $47/45/45$ \\
Median $N_{\mathrm{int}}/N_{\mathrm{leaf}}$ & $0.957$ & $0.957$ \\
\hline
\end{tabular}
\end{table}

Interval pruning reduces visits on multi-coordinate predicates in both
branches. The gcd test gives no additional node reduction in this cell.
The branches have different node triples on six of the $50$ pairs.
The archive contains all source and reduced bases, transformations,
complete output sets, and per-rule counts.

\FloatBarrier

\subsection{Matched dimension and arithmetic sweeps}
\label{sec:exp-scaling}

We benchmark two families of seeded synthetic inputs with an exact
Python implementation of
Algorithm~\ref{alg:single-tree}. Each instance uses the same ordered
basis, radius, predicate, and child order for all three rules.
All searches exhaust the fixed-radius List task. A visit counts one
recursive call, including the root, rejected nodes, and leaves.
The Leaf baseline omits the continuous-predicate state updates.

\begin{figure}[tb]
\centering
\includegraphics[width=\linewidth]{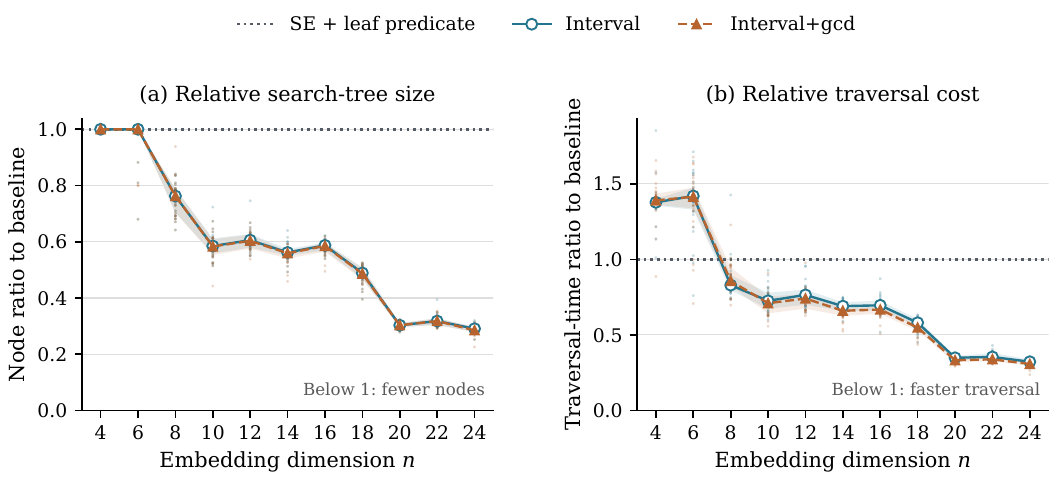}
\caption{Changes relative to standard enumeration with a leaf predicate
in the Kannan dimension sweep.
Each cell contains $30$ distinct inputs with $M=1$ and $R_0^2=n$.
Panels show paired node-count and traversal-time ratios to the Leaf
baseline. The horizontal line at one marks equal cost. Values below
one indicate savings. Faint points show per-input ratios. Curves show
medians with descriptive interquartile bands.
The two predicate curves nearly overlap, indicating limited additional
gcd pruning in this family.}
\label{fig:dimension-scaling}
\end{figure}

\begin{figure}[tb]
\centering
\includegraphics[width=\linewidth]{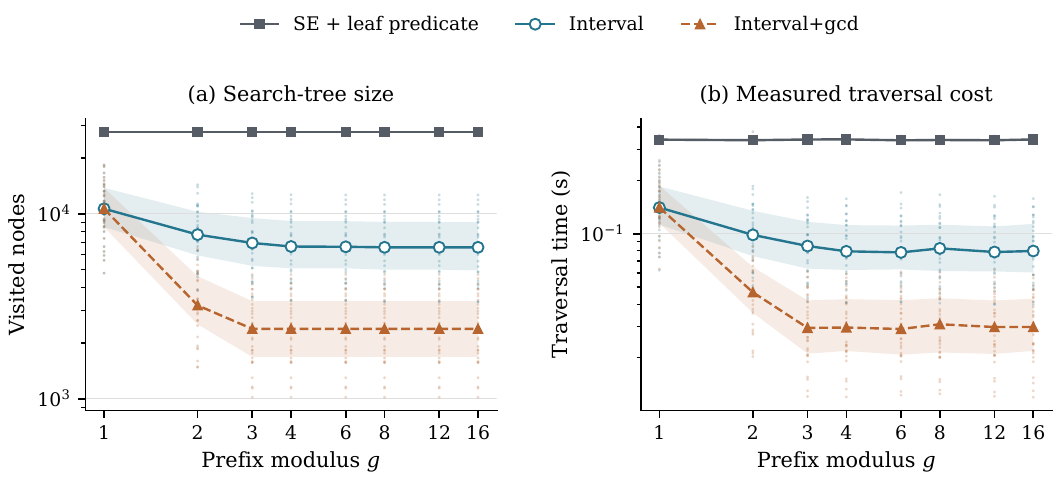}
\caption{Additional pruning from integer reachability at $n=12$ and
$R_0^2=4$. Each seed uses the same unitriangular basis across the
moduli $g$. Curves show median node counts and traversal times,
with interquartile bands over $30$ inputs. Faint points show
individual inputs.
All three rules solve the same List task within each cell.}
\label{fig:modulus-sweep}
\end{figure}

\paragraph{Protocol and timing.}
Each parameter cell contains $30$ distinct complete inputs.
We examine seeds in ascending order from $20261120$ and discard exact
duplicate tasks before running the search. A task is specified by its
ordered basis, predicate, allowed set, and radius.
The archive records all accepted and discarded seeds.
After one warmup per rule, we time three repetitions in a seeded random
rule order. We use Python~3.12.14 and SymPy~1.14.0 on an AMD EPYC~9V74
processor. We first take the median of three traversals for each input
and rule. Figure~\ref{fig:dimension-scaling} divides each input's node
count and traversal time by its corresponding Leaf value.
Figure~\ref{fig:modulus-sweep} retains absolute counts and times.
Faint points show individual inputs. Curves show medians over the
$30$ inputs, with descriptive interquartile bands. Reported ratios are
medians of within-instance ratios.
Traversal time includes output construction and excludes preparation
and independent verification. We record LLL, GSO, and predicate preparation
separately. The data archive contains all inputs, seeds, complete
outputs, and raw timings.

\paragraph{Dimension sweep.}
We fix $M=1$ and test every even embedding dimension from $4$ to $24$.
The body basis has diagonal entries $3$ and superdiagonal entries
sampled uniformly from $\{-1,0,1\}$. All other off-diagonal entries
are zero. Target entries are independent uniform signs.
We apply LLL with $\delta=0.99$, transport $p=e_n$, and set $R_0^2=n$.
The vectors with zero original body coefficients and embedding
coefficient $\pm1$ lie on the radius-$R_0$ boundary.
Figure~\ref{fig:dimension-scaling} shows the changes relative to the
Leaf baseline on the resulting reduced bases.

At $n=4$, all three rules visit seven nodes. The median paired
Interval/Leaf traversal ratio is $1.378$, so the extra test costs more
than it saves. At $n=24$, the corresponding node and traversal ratios
are $0.291$ and $0.322$. Additional gcd savings occur on only $17/330$
Kannan instances. This comparison measures the cost of using the
linear predicate before a full vector is available.

\paragraph{Arithmetic sweep.}
We fix $n=12$, $R_0^2=4$, $C=\{-1,1\}$, and use
\[
 B_{ii}=1,\qquad B_{i,i+1}\in\{-1,1\},\qquad
 p_g=(g,\ldots,g,1)^{\top}.
\]
The superdiagonal signs are independently uniform, and all other
entries are zero. We select $30$ distinct bases once and reuse them for
$g\in\{1,2,3,4,6,8,12,16\}$. The basis is unimodular, so its lattice
is $\mathbb Z^{12}$. This family isolates integer reachability.
Changing $g$ changes the input predicate, while the three rules remain
matched within each cell.

For $g=1$, the gcd test leaves the node count unchanged on every input.
For every tested $g\ge2$, it saves visits on all $30$ inputs.
At $g=4$, the median paired ratios of Interval+gcd to Interval are
$0.370$ for nodes and $0.374$ for traversal time. The joint node curve then remains flat
on the tested larger moduli.

For $g\ge4$, the first suffix already exhibits the saturation mechanism.
Here $z_n=(Bz)_n\in\{-2,-1,0,1,2\}$ and $c\in\{-1,1\}$.
Thus $g\mid(c-z_n)$ forces $z_n=c$.
Increasing $g$ cannot strengthen this first congruence rejection.
The gain here comes from excluding integer-unreachable values that
remain inside the continuous interval.

\paragraph{Verification and preparation costs.}
All $570$ parameterized tasks return identical complete sets under
the three rules. They comprise $330$ Kannan tasks and $240$ arithmetic
tasks. Timing each rule three times gives $5130$ timing records.
An independent coefficient grid checks all $90$ Kannan tasks with
$n\le8$. A separate small-case suite checks
$30$ instances against coefficient grids.
For every arithmetic instance, we also enumerate the $9992$ nonzero
integer vectors with squared norm at most $4$ in physical coordinates. The supplementary material contains the separately measured
preparation costs.

\subsection{Comparison of complete search costs}
\label{sec:exp-method-comparison}

We compare three exact search routes on a denser Kannan family.
The body basis has diagonal entries $3$ and independent uniform
entries in $\{-1,0,1\}$ at every strictly upper-triangular position.
We retain the other generation and reduction settings of the dimension
sweep. For $n\in\{4,6,8,10,12,16\}$, we select $30$ distinct complete
inputs per dimension before searching.

\emph{SE+leaf} uses the Schnorr--Euchner Leaf traversal of
Section~\ref{sec:exp-scaling}. \emph{Single-tree} adds Interval+gcd in the same ordered
basis. \emph{Layer+kernel-LLL} constructs a compatible integer completion,
reduces the full kernel basis with LLL at $\delta=0.99$, and lists each
admitted layer by exact kernel-CVP enumeration
(Theorem~\ref{thm:exact-layers}).
All routes solve the same fixed-radius List task, retain both signs,
and return coefficients in the common input basis.

We use the environment and randomized three-repeat protocol above.
Each recorded total measures method-specific preparation followed by
complete traversal, including output reconstruction.
Preparation includes GSO for every route, predicate setup for Single-tree,
and completion, kernel reduction, GSO, and target setup for the layered
route. Common input LLL is recorded separately and excluded from these
totals. Unlike the stage-accounted costs in
the supplementary material, these totals are measured directly
on every repetition.

\begin{figure}[tb]
\centering
\includegraphics[width=\linewidth]{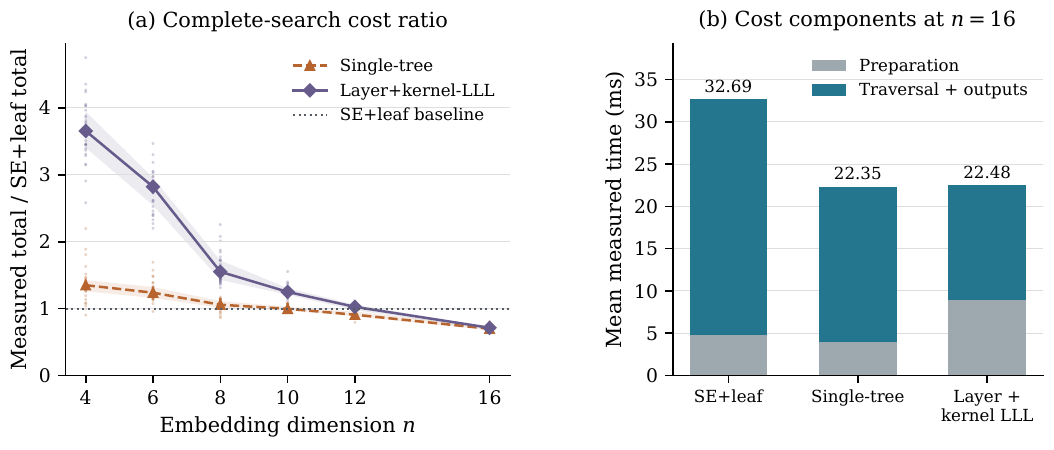}
\caption{Complete search costs on dense upper-triangular Kannan inputs.
Each dimension contains $30$ distinct inputs.
(a) Paired ratios of measured total time to SE+leaf. Each input contributes
the median of three repetitions. Points, curves, and bands show individual
ratios, medians, and descriptive interquartile ranges.
(b) Additive mean preparation and traversal costs at $n=16$, averaged over
the $30$ inputs and three repetitions per method. These component means
are distinct from the paired medians in panel (a).}
\label{fig:method-comparison}
\end{figure}

All $180$ tasks give identical complete outputs under the three routes,
yielding $1620$ timing records. Independent coefficient grids verify
all $90$ tasks with $n\le8$. Every task also checks the output and node
correspondence between layered CVP and its matched kernel-first subtrees
(Proposition~\ref{prop:layer-subtree-equivalence}). The layered route
changes the ordered basis, so its node counts and those of the single-tree
routes are not treated as equal units of computational cost.

At $n=4$, the median paired total-time ratios to SE+leaf are $1.349$
for Single-tree and $3.655$ for Layer+kernel-LLL. Preparation and testing
cost more than they save at this scale. At $n=16$, the ratios are
$0.698$ and $0.713$, respectively. The median ratio of Single-tree time to Layer+kernel-LLL time
is $0.995$, indicating comparable costs in this cell.
The layered route reduces traversal cost but spends more on preparation
(Figure~\ref{fig:method-comparison}).

\FloatBarrier

\subsection{Minimum search and interruption checks}
\label{sec:exp-semantics}

We implemented an exact-arithmetic reference version of Minimum mode in
Algorithm~\ref{alg:single-tree}. The suite contains $72$ distinct integer
inputs of ranks $2$--$5$: $12$ diagnostic inputs and $60$ seeded inputs,
with $15$ seeded inputs per rank. The independent coefficient grid of
Section~\ref{sec:exp-setup} gives $32$ nonempty reference sets and $40$
empty sets. We compare minimum squared norms to allow for tied optimizers.
Table~\ref{tab:semantic-checks} reports the checks.

\begin{table}[!htbp]
\centering
\normalsize
\caption{Minimum and interruption checks. Each input uses the \emph{Leaf},
\emph{Interval}, and \emph{Interval+gcd} variants. Interruption rows rerun the
same input--variant pairs under the stated stopping condition.}
\label{tab:semantic-checks}
\begin{tabularx}{\linewidth}{@{}>{\raggedright\arraybackslash}p{0.26\linewidth}>{\raggedright\arraybackslash}Xr@{}}
\toprule
Check & Acceptance criterion & Passed \\
\midrule
Nonempty reference
& Feasible output with the exact reference minimum norm. & $96/96$ \\
Empty reference
& Return $\mathsf{NoSolutionWithinRadius}$. & $120/120$ \\
Incumbent trace
& Retain $R_0^2$ before the first feasible incumbent.
Update only with feasible vectors. Later updates strictly decrease the norm.
& $216/216$ \\
Before-root interruption
& Return $\mathsf{Unknown}$ without an absence claim. & $216/216$ \\
After-incumbent interruption
& Return $\mathsf{Unknown}$ with a feasible witness and no optimality claim.
& $93/93$ \\
Interior node budget
& Return $\mathsf{Unknown}$ at the recorded pending call. & $168/168$ \\
Exact completion budget
& Complete exhaustively with the same incumbent trace. & $216/216$ \\
\bottomrule
\end{tabularx}
\end{table}

The interruption hooks stop before an unprocessed, radius-admitted
recursive call. Three nonempty runs finish immediately after their first
incumbent, so they do not enter the post-incumbent interruption count.
Runs without an incumbent are also excluded from that row.
A traversal consisting only of the root has no interior interruption
point. This excludes $48$ runs from the interior-budget row.

For $B=\operatorname{diag}(1,3)$, $p=e_2$, $C=\{1\}$, and $R_0^2=9$,
the Leaf traversal visits eight infeasible leaves before accepting
its only incumbent, $x=(0,3)^\top$.
The shorter infeasible vectors leave the radius unchanged.
For $B=\left[\begin{smallmatrix}2&1\\0&1\end{smallmatrix}\right]$,
$p=e_1$, $C=\{1\}$, and $R_0^2=10$, the incumbent squared norm decreases
from $4$ to $2$. The post-incumbent hook instead returns
$\mathsf{Unknown}$ with the feasible witness of squared norm $4$.

The archive retains all inputs, independent reference sets, and $1032$
execution records, including node traces, incumbent updates, and
interruption points. Run \path{run_validation.py} to regenerate the
records. The separate script \path{audit_records.py} checks them
without calling the recursive search engine.

\FloatBarrier

\section{Conclusion}
\label{sec:conclusion}
The same dual constraint gives global layer bounds and local conditional
enumeration tests. Prefix congruence adds integer information to the
continuous range. Together, these conditions reject infeasible branches
while preserving exhaustive listing and minimum search.
Compatible completions preserve the geometry of a prescribed predicate.
Optimizing the normal with a fixed completion column instead solves an
affine dual-lattice closest vector problem.

The experiments identify when these tests save search work and when their
cost dominates. Interval pruning helps as the tested Kannan dimension grows.
The arithmetic family isolates congruence savings and their saturation.
Layered search trades reduced traversal for completion and kernel-reduction
costs. The resulting choice depends on both the conditional search space
and the preparation required to exploit it.

\FloatBarrier
\appendix

\section{Proofs for the rank-\texorpdfstring{$k$}{k} extension}
\label{app:rank-k}
We use the notation of Subsection~\ref{sec:rankk}. The matrix $B$ has full
column rank and $G=B^{\top}B\succ0$. The matrix $P\in\mathbb Z^{n\times k}$
has rank $k$, where $1\le k<n$. 

\subsection{Primitive integer completion}
\label{subsec:rank-k-primitive}

\begin{proposition}[Primitive completion]
\label{prop:rank-k-primitive-completion}
The following are equivalent:
\begin{enumerate}[label=(\roman*),leftmargin=*]
\item $P^{\top}\mathbb Z^n=\mathbb Z^k$;
\item the gcd of the maximal minors of $P$ is one;
\item there exist integer matrices
$W\in\mathbb Z^{n\times(n-k)}$ and $Q\in\mathbb Z^{n\times k}$ such that
\[
P^{\top}W=0,\qquad P^{\top}Q=I_k,\qquad
U=[W~Q]\in\mathrm{GL}_n(\mathbb Z).
\]
\end{enumerate}
Every such $U$ gives unique integer coordinates
\[
z=Wy+Qc,\qquad y\in\mathbb Z^{n-k},\qquad c=P^{\top}z\in\mathbb Z^k.
\]
\end{proposition}

\begin{proof}
Take a Smith normal form
\[
A P^{\top}C=[S\ 0],\qquad
A\in\mathrm{GL}_k(\mathbb Z),\quad
C\in\mathrm{GL}_n(\mathbb Z),\quad
S=\operatorname{diag}(s_1,\ldots,s_k),
\]
with positive $s_1\mid\cdots\mid s_k$. The index of $P^{\top}\mathbb Z^n$
in $\mathbb Z^k$ equals the gcd of the maximal minors. Both equal
$\prod_i s_i$~\cite{newman1972,cohen1993}. Thus (i) and (ii) are equivalent.
Surjectivity holds exactly when every invariant factor is one.

Assume $P^{\top}$ is onto. Form $Q$ from integer preimages of the standard
basis vectors of $\mathbb Z^k$. Then $P^{\top}Q=I_k$. Choose an integer
basis $W$ of $K=\ker(P^{\top})\cap\mathbb Z^n$. For any $z\in\mathbb Z^n$,
put $c=P^{\top}z$. Since $z-Qc\in K$, we obtain $z=Wy+Qc$ for some
$y\in\mathbb Z^{n-k}$. Applying $P^{\top}$ determines $c$ uniquely.
The basis property of $W$ then determines $y$. Hence
\[
\mathbb Z^n=W\mathbb Z^{n-k}\oplus Q\mathbb Z^k.
\]
Thus $[W~Q]$ is unimodular. Conversely, $P^{\top}Q=I_k$ implies
surjectivity.
\end{proof}

\subsection{Representer and certified quotient ellipsoid}
\label{subsec:rank-k-certified-ellipsoid}

\begin{proof}[Proof of Theorem~\ref{thm:rank-k-representer-identity}]
Recall
\[
D_P=BG^{-1}P,\qquad H_P=D_P^{\top}D_P=P^{\top}G^{-1}P.
\]
Since $G^{-1}\succ0$ and $P$ has full column rank, $H_P\succ0$.
Moreover
\[
D_P^{\top}B=P^{\top},
\]
so $D_P^{\top}Bz=P^{\top}z$. If $y\in\ker(P^{\top})$, then
$D_P^{\top}By=0$. Dimension counting inside $\operatorname{span}(B)$
therefore gives
\[
\operatorname{span}(D_P)=
\bigl(B\ker(P^{\top})\bigr)^{\perp}\cap\operatorname{span}(B).
\]
For $c\in\mathbb R^k$, define
\[
x_c=D_PH_P^{-1}c.
\]
Then $D_P^{\top}x_c=c$. For any other feasible $x$ with
$D_P^{\top}x=c$, the difference $x-x_c$ is orthogonal to
$\operatorname{span}(D_P)$. Since $x_c\in\operatorname{span}(D_P)$, we have
\[
\|x\|_2^2=\|x_c\|_2^2+\|x-x_c\|_2^2,
\qquad
\|x_c\|_2^2=c^{\top}H_P^{-1}c.
\]
Thus $x_c$ is the unique minimum-norm representative. If $\|x\|_2\le R$,
then $c^{\top}H_P^{-1}c\le R^2$. Since $H_P\succ0$, the ellipsoid is
bounded. Its intersection with the reachable lattice $P^{\top}\mathbb Z^n$
is therefore finite. For primitive predicates this lattice is $\mathbb Z^k$
by Proposition~\ref{prop:rank-k-primitive-completion}.
\end{proof}

\subsection{Transverse geometry}
\label{subsec:rank-k-trinity}
Assume now that $P$ is primitive and $U=[W~Q]$ is a compatible
kernel-first completion.

\begin{lemma}
\label{lem:rank-k-transverse-component}
The orthogonal projector onto $\operatorname{span}(D_P)$ is
\[
\Pi_P=D_PH_P^{-1}D_P^{\top},
\]
and
\[
\Pi_PBQ=D_PH_P^{-1},\qquad
\operatorname{vol}_k(\Pi_PBQ)=\frac{1}{\sqrt{\det H_P}}.
\]
\end{lemma}

\begin{proof}
The full-column-rank projector formula applies. Since
$D_P^{\top}BQ=P^{\top}Q=I_k$,
\[
\Pi_PBQ=D_PH_P^{-1}.
\]
Its Gram matrix is $H_P^{-1}$, so the projected $k$-volume is
$1/\sqrt{\det H_P}$.
\end{proof}

\begin{proof}[Proof of Theorem~\ref{thm:rank-k-completion-geometry-trinity}]
The substitution $c=H_P^{1/2}u$ maps $\|u\|_2\le R$ bijectively onto
the quotient ellipsoid. Therefore
\[
\operatorname{vol}_k(E_R(P))
=\omega_kR^k\sqrt{\det H_P},
\qquad
\omega_k=\frac{\pi^{k/2}}{\Gamma(k/2+1)}.
\]
The completed Gram matrix is
\[
U^{\top}GU=
\begin{pmatrix}
W^{\top}GW&W^{\top}GQ\\
Q^{\top}GW&Q^{\top}GQ
\end{pmatrix}.
\]
Unimodularity gives $\det(U^{\top}GU)=\det G$. The Schur complement of
$W^{\top}GW$ is the Gram matrix of the projection of $BQ$ orthogonal
to $\operatorname{span}(BW)$. By
Lemma~\ref{lem:rank-k-transverse-component}, this projected Gram matrix
is $H_P^{-1}$. Hence
\[
\det G=\det(W^{\top}GW)\det(H_P^{-1}),
\qquad
\det_{n-k}(\Lambda_P)=\Delta_B\sqrt{\det H_P}.
\]
After orthogonalizing the kernel columns, we orthogonalize $\Pi_PBQ$
to obtain the final $k$ GSO vectors. The product of their lengths equals
its $k$-volume, namely $1/\sqrt{\det H_P}$. This proves the terminal-block
identity. Multiplying by the kernel covolume proves the last identity.
\end{proof}

\begin{corollary}
\label{cor:rank-k-terminal-individual}

For fixed $B$, primitive $P$, and quotient-coordinate order, every
kernel-first compatible completion has the same final $k$ GSO lengths.
Writing $S=H_P^{-1}$,
\begin{equation}
\label{eq:terminal-principal-minors}
r_{n-k+j}^{\,2}
=
\frac{\det S_{1:j,1:j}}{\det S_{1:j-1,1:j-1}},
\qquad 1\le j\le k,
\end{equation}
where the empty determinant is one.
\end{corollary}

\begin{proof}
The projected ordered columns $D_PH_P^{-1}$ have fixed Gram matrix
$S$. Each leading Gram determinant equals the product of the corresponding
squared GSO lengths. Successive ratios give
\eqref{eq:terminal-principal-minors}.
\end{proof}

\section{Alternative conditional-Gram derivation}
\label{app:gram-interval}
We derive the interval of Section~\ref{sec:single-tree} using the Schur
complement.

\begin{proposition}
\label{prop:conditional-gram}
For $1\le k\le n$, partition
\[
G=\begin{pmatrix}A&E\\E^{\top}&F\end{pmatrix},\qquad
p=\begin{pmatrix}a\\b\end{pmatrix},\qquad
z=\begin{pmatrix}u\\v\end{pmatrix},
\]
where $A\in\mathbb R^{k\times k}$ and the suffix $v$ is fixed. At
active radius $R$, set
\begin{equation}
\label{eq:conditional-data}
\bar u=-A^{-1}Ev,\qquad
\rho^2=R^2-v^{\top}(F-E^{\top}A^{-1}E)v,
\qquad
m_v=b^{\top}v+a^{\top}\bar u.
\end{equation}
If $\rho^2<0$, no real ball-feasible completion exists. Otherwise,
with $\rho=\sqrt{\rho^2}$, the ball-feasible real completions
are exactly those satisfying
\begin{equation}
\label{eq:conditional-ellipsoid}
(u-\bar u)^{\top}A(u-\bar u)\le\rho^2,
\end{equation}
and their predicate values fill
\begin{equation}
\label{eq:conditional-predicate-interval}
J_v(R)=[m_v-h_v,m_v+h_v],
\qquad
h_v=\rho\sqrt{a^{\top}A^{-1}a}.
\end{equation}
\end{proposition}

\begin{proof}
Completing the square gives
\[
z^{\top}Gz
=(u-\bar u)^{\top}A(u-\bar u)
+v^{\top}(F-E^{\top}A^{-1}E)v.
\]
This proves the residual-radius test and
\eqref{eq:conditional-ellipsoid}. Since
$p^{\top}z-m_v=a^{\top}(u-\bar u)$, metric Cauchy--Schwarz gives
\[
|p^{\top}z-m_v|
\le
\sqrt{a^{\top}A^{-1}a}
\sqrt{(u-\bar u)^{\top}A(u-\bar u)}.
\]
When $a\neq0$ and $\rho>0$, equality is attained at
\[
u=\bar u\pm
\frac{\rho A^{-1}a}{\sqrt{a^{\top}A^{-1}a}}.
\]
Convexity gives every intermediate value. If $a=0$ or $\rho=0$, the
interval is a singleton.
\end{proof}

To recover Theorem~\ref{thm:gso-predicate-recurrence}, write the GSO
factorization in block form:
\[
U=\begin{pmatrix}U_{11}&U_{12}\\0&U_{22}\end{pmatrix},\qquad
D_1=\operatorname{diag}(r_1^2,\ldots,r_k^2),\quad
D_2=\operatorname{diag}(r_{k+1}^2,\ldots,r_n^2).
\]
From $G=U^{\top}\operatorname{diag}(D_1,D_2)U$ and
$U^{\top}\eta=p$,
\[
\rho^2=R^2-\ell_{k+1},\qquad
 a^{\top}A^{-1}a=\alpha_k,\qquad
 m_v=m_k.
\]
Thus \eqref{eq:conditional-predicate-interval} equals
\eqref{eq:gso-real-interval}. Corollary~\ref{cor:gso-congruence} supplies
the separate integer condition.

\section{Optional integer-box refinement}
\label{app:box-interval}
Integer coordinate bounds give an optional necessary test.

\begin{corollary}
\label{cor:safe-coefficient-bounds}
Under Proposition~\ref{prop:conditional-gram}, assume $\rho^2\ge0$.
Every ball-feasible integer completion satisfies
\begin{equation}
\label{eq:safe-coefficient-bounds}
L_j=
\left\lceil
\bar u_j-\rho\sqrt{(A^{-1})_{jj}}
\right\rceil
\le u_j\le
\left\lfloor
\bar u_j+\rho\sqrt{(A^{-1})_{jj}}
\right\rfloor
=U_j.
\end{equation}
If any $L_j>U_j$, no integer completion exists inside the ball. Otherwise, with
$s=b^{\top}v$, define
\begin{equation}
\label{eq:box-predicate-interval}
\begin{split}
L_{\mathrm{rem}}&=\sum_{j=1}^k\min\{a_jL_j,a_jU_j\},\\
U_{\mathrm{rem}}&=\sum_{j=1}^k\max\{a_jL_j,a_jU_j\},\\
J_v^{\mathrm{box}}&=[s+L_{\mathrm{rem}},s+U_{\mathrm{rem}}].
\end{split}
\end{equation}
Every feasible integer predicate value lies in $J_v^{\mathrm{box}}$.
\end{corollary}

\begin{proof}
Metric Cauchy--Schwarz applied to the coordinate functional $e_j$ in
\eqref{eq:conditional-ellipsoid} gives
\[
|u_j-\bar u_j|
\le
\rho\sqrt{(A^{-1})_{jj}}.
\]
Taking integer ceilings and floors gives
\eqref{eq:safe-coefficient-bounds}. Bound each term $a_ju_j$ by its
endpoint extrema to obtain \eqref{eq:box-predicate-interval}.
\end{proof}

\paragraph{Optional box test.}
Use the box rule alone or with the continuous test in
Algorithm~\ref{alg:single-tree}. Reject a node if any integer coordinate
interval is empty, or if no $c\in C_{R_0}(p)$ lies in
$J_v^{\mathrm{box}}$. When combining tests, require the same candidate
value $c$ to pass every enabled condition. Rational inputs allow exact
endpoint comparisons. Bounds computed after fixing another undecided
coordinate do not cover the original node. With principal-block factorizations and inverse diagonals precomputed
for each level, constructing the full box takes at most $O(n^2)$
arithmetic operations per tested node.

\section{Companion approximation relations}
\label{app:other-approximation-relations}
\begin{remark}
\label{cor:companion-geometric-transfer}
Under the normal-quality hypothesis of Corollary~\ref{thm:transfer},
Proposition~\ref{thm:trinity} gives, for compatible kernel-first completions,
\begin{align}
r_n(p)&\ge\gamma^{-1}r_n(p^\star),\label{eq:transfer-height}\\
\det_{n-1}\Lambda_0(B,p)
&\le\gamma\,\det_{n-1}\Lambda_0(B,p^\star),\label{eq:transfer-covolume}\\
\operatorname{gap}_p(c)
&\ge\gamma^{-1}\operatorname{gap}_{p^\star}(c),
\label{eq:transfer-gap}
\end{align}
where $\operatorname{gap}_p(c)=|c|/\nu_B(p)$ for $c\in\mathbb Z$.
\end{remark}

\begin{proposition}
\label{prop:width-tightness}
For every $\gamma>1$, there exist a basis $B$, a primitive column $q$,
an optimal normal $p^\star\in\mathcal A_q$, and a
$\gamma$-approximate normal $\widehat p\in\mathcal A_q$ such that
\[
\nu_B(\widehat p)=\gamma\nu_B(p^\star),
\qquad
\lim_{R\to\infty}
\frac{W_R(\widehat p)}{W_R(p^\star)}=\gamma.
\]
\end{proposition}

\begin{proof}
Set $q=e_1$, so
\[
\mathcal A_q=\{(1,t)^{\top}:t\in\mathbb Z\}.
\]
Choose
\[
G^{-1}=\operatorname{diag}(a^2,b^2),\qquad
p^\star=(1,0)^{\top},\qquad
\widehat p=(1,m)^{\top},
\]
with $a>0$ and $m\in\mathbb Z\setminus\{0\}$. Then $p^\star$ is the
unique minimizer over $\mathcal A_q$,
\[
\nu_B(p^\star)=a,
\qquad
\nu_B(\widehat p)^2=a^2+m^2b^2.
\]
Set
\[
b=\frac{a}{|m|}\sqrt{\gamma^2-1}.
\]
Then $\nu_B(\widehat p)=\gamma\nu_B(p^\star)$.
The expansion $W_R(p)=2R\nu_B(p)+O(1)$ gives the limit.
\end{proof}

\section{Layer correspondence and auxiliary normal design}
\label{app:search-interfaces}
We compare layered search with kernel-first enumeration, then specify
the free-normal design interface. Theorem~\ref{thm:exact-layers} gives
the exact layer reduction.

\subsection{Projected radius and sign symmetry}
\label{sec:exact-alg}

\begin{proposition}
\label{prop:layer-radius-symmetry}
Let $A_0=BW$, $t_c=-cBq$, and let $\Pi_0$ denote the orthogonal
projector onto $\operatorname{span}(A_0)$. Then
\begin{equation}
\label{eq:projected-layer-radius}
\|A_0y-t_c\|_2^2
=
\|A_0y-\Pi_0t_c\|_2^2
+
\frac{c^2}{\nu_B(p)^2}.
\end{equation}
Thus layer $c$ inside the radius-$R$ ball gives a kernel-CVP problem
with target $\Pi_0t_c$ and squared radius
\[
R^2-\frac{c^2}{\nu_B(p)^2}.
\]
A negative squared radius certifies that the layer is empty in the ball.
Moreover,
\[
\Lambda_{-c}(B,p)=-\Lambda_c(B,p),
\]
so opposite layers have equal minima.
\end{proposition}

\begin{proof}
The two terms in \eqref{eq:projected-layer-radius} are orthogonal, and
Proposition~\ref{thm:trinity} gives
\[
\|(I-\Pi_0)t_c\|_2=\frac{|c|}{\nu_B(p)}.
\]
The symmetry follows by negation.
\end{proof}

\subsection{Layer and kernel-CVP subtree correspondence}

\begin{proposition}
\label{prop:layer-subtree-equivalence}
Fix a compatible kernel-first basis
\[
BT=[BW~Bq]
\]
and a nonzero $c\in\mathbb Z$ satisfying $|c|\le R\nu_B(p)$. Set
\[
R_c^2:=R^2-\frac{c^2}{\nu_B(p)^2}.
\]
Enumerate the fixed-$c$ subtree of $BT$ at radius $R$ and the CVP
instance on $BW$ with target $-c\Pi_0Bq$ and squared radius $R_c^2$.
Use the same kernel-coordinate order and deterministic enumeration rule
in both searches, with no additional kernel reduction. Then
$y\mapsto(y,c)$ gives a depth-preserving bijection between their
radius-admissible nodes. Their counts coincide if the fixed-$c$ node and
CVP root use the same counting convention.
\end{proposition}

\begin{proof}
Let $\widetilde\mu_{j,i}$ and $\widetilde r_i$ be the GSO data of
$BT=[BW~Bq]$. The first $n-1$ GSO vectors are those of $BW$.
At kernel level $i$, the fixed-$c$ subtree admits a suffix precisely when
\[
c^2\widetilde r_n^2
+
\sum_{h=i}^{n-1}\widetilde r_h^2
\left(
y_h+
\sum_{j=h+1}^{n-1}\widetilde\mu_{j,h}y_j
+c\widetilde\mu_{n,h}
\right)^2
\le R^2.
\]
By Proposition~\ref{thm:trinity},
\[
\widetilde r_n^2=\nu_B(p)^{-2}.
\]
The target $-c\Pi_0Bq$ has GSO coordinates
$-c\widetilde\mu_{n,h}$ in the basis $BW$. Its CVP partial-radius
condition is therefore
\[
\sum_{h=i}^{n-1}\widetilde r_h^2
\left(
y_h+
\sum_{j=h+1}^{n-1}\widetilde\mu_{j,h}y_j
+c\widetilde\mu_{n,h}
\right)^2
\le
R_c^2.
\]
The two conditions coincide, so the admissible nodes correspond under
$y\mapsto(y,c)$.
\end{proof}

\subsection{Auxiliary designed-normal interface}
\label{sec:build-T}
For rational full-column-rank $B$ and primitive $q$, the construction
in Theorem~\ref{thm:affine-cvp} uses a $\gamma$-CVP oracle as follows.
Choose $p_0\in\mathbb Z^n$ with $p_0^{\top}q=1$ and a full integer
basis $H$ of $K_q$. Set
\[
A=BG^{-1}H,\qquad t=-BG^{-1}p_0.
\]
The oracle returns coefficients $y\in\mathbb Z^{n-1}$ satisfying
$\|Ay-t\|_2\le\gamma\operatorname{dist}(t,\Lambda(A))$, or
$\mathsf{Unknown}$. In the latter case, return $\mathsf{Unknown}$.
Otherwise, set $p=p_0+Hy$ and compute a full integer basis $W$ of $K_p$.
Then $p^{\top}q=1$, $T=[W~q]\in\mathrm{GL}_n(\mathbb Z)$, and
\[
\nu_B(p)\le
\gamma\min_{\widetilde p\in\mathcal A_q}\nu_B(\widetilde p).
\]

Let $\Pi_q$ be the orthogonal projector onto
$\operatorname{span}(\mathcal M_q)$. An oracle restricted to this span
may use $t'=\Pi_qt$. For $w\in\mathcal M_q$,
\[
\|w-t\|_2^2=\|w-t'\|_2^2+\|t-t'\|_2^2.
\]
Thus projection preserves exact minimizers and, for $\gamma\ge1$,
a $\gamma$-approximate projected solution is also $\gamma$-approximate
for the full objective. Include the orthogonal residual when reporting
$\nu_B(p)$.

\FloatBarrier
\section*{Author statements}
\begin{funding}
This work was supported by the National Natural Science Foundation of China
(grant no.\ T2600105).
\end{funding}
\begin{conflictofinterest}
The authors declare that they have no competing interests.
\end{conflictofinterest}
\begin{dataavailability}
The programs, generated inputs, complete computational records, and
verification scripts supporting this study are provided in the
supplementary material.
\end{dataavailability}

\end{document}